\documentclass[manuscript,screen,nonacm]{acmart}
\AtBeginDocument{%
  }
\usepackage{tabularx}
\usepackage{xltabular}

\setcopyright{none}
\renewcommand\footnotetextcopyrightpermission[1]{}

\begin{document}

\title{Budgeted Oversight of AI Pre-Visit Summaries of Wearable Data in Type 2 Diabetes}

\author{Melvin Mokhtari}
\affiliation{%
  \department{David R. Cheriton School of Computer Science}
  \institution{University of Waterloo}
  \city{Waterloo}
  \state{Ontario}
  \country{Canada}}
\email{mmokhtar@uwaterloo.ca}

\renewcommand{\shortauthors}{M. Mokhtari}

\begin{abstract}
Wearables and continuous glucose monitors record how people with type 2 diabetes live between visits, yet family physicians rarely see these data. An AI system can turn 14 days of glucose, activity and sleep data into a one-page summary before each visit, but language models still make errors, and asking clinicians to verify every line adds the workload the summary is meant to remove. This paper proposes Oversight Budgeting, a process that treats the checking of AI output as clinical work with a fixed time budget. A Summary Evidence Label tags each statement as measured or interpreted, names data gaps and flags at most three statements for a one-tap answer. Software, nurses, clinicians and an AI steward share the remaining checks, and a monthly audit with a statistical decision rule can switch AI interpretation off. The paper reviews frameworks for digital transformation and AI adoption, plans a staged rollout in Ontario team-based primary care, and designs a randomized experiment with 210 clinicians and a cluster-randomized trial in 20 clinics to test whether the process keeps errors out of the record without adding clinician time.
\end{abstract}

\maketitle

In Canada, most people with type 2 diabetes (T2D) are cared for by family physicians~\cite{szafran2019interprofessional}, and much of what happens between visits reaches the clinician through recall, which is unreliable. In a 14-day pilot in older adults with multimorbidity, participants recalled most symptoms as worse than they had recorded in real time~\cite{mindlis2026recall}. Self-reported physical activity agrees weakly to moderately with direct measurement~\cite{prince2008comparison}, and middle-aged adults reported 6.8 hours of nightly sleep against 6.0 hours measured by actigraphy~\cite{lauderdale2008sleep}. Wearables measure activity and sleep directly, but their data seldom reach the chart. Of 2,222 physicians surveyed by the American Medical Association (AMA) in six countries in 2026, only 3\% had never reviewed wearable data. Yet in no country did more than 6\% integrate such data into workflows, and primary care physicians were among those integrating least~\cite{ama2026wearable}. Glucose data will add to the stream, as the American Diabetes Association's 2026 Standards of Care recommend continuous glucose monitoring (CGM) for adults on any diabetes treatment where it helps management~\cite{ada2026technology}.

\begin{figure}[ht]
  \centering
  \includegraphics[width=\linewidth]{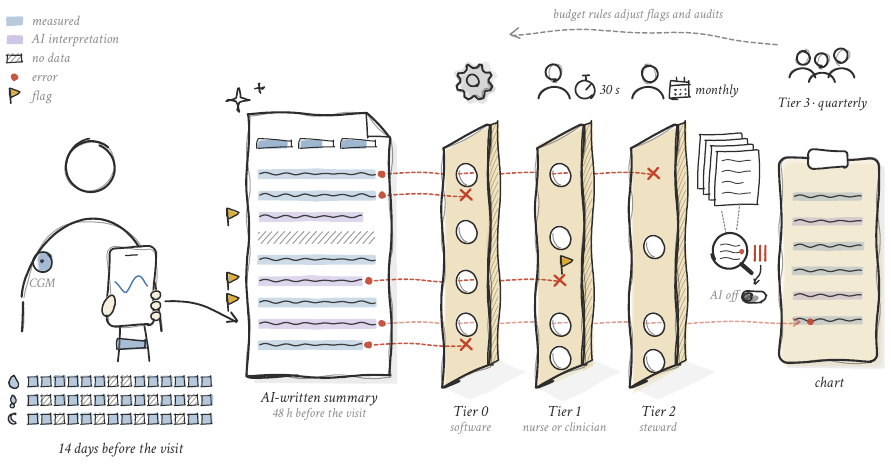}
  \caption{Oversight Budgeting in one picture. A patient's CGM, wristband and phone supply 14 days of data, with missing days hatched. Forty-eight hours before the visit, an AI system turns them into a one-page summary that marks measured statements, AI interpretations and a few flags. The checks are stacked like the layers of Reason's Swiss cheese model~\cite{reason2000human}. Software stops wrong numbers and dates before filing (Tier~0). The nurse or clinician answers only the flags, within a 30-second default budget (Tier~1). Each month the AI steward audits a random sample of statements drawn from all summaries, and three or more major errors in the sample switch AI interpretations off (Tier~2). A quarterly committee reviews the results and the budget rules (Tier~3). The number of errors stopped at each layer is illustrative. A faint path shows the rare error that passes every layer, and the monthly sample measures how often that happens.}
  \Description{Hand-drawn diagram. On the left, a patient with a glucose sensor on the arm holds a phone, with a wristband on the wrist. Below are three strips of 14 days for glucose, steps and sleep, with some days hatched as missing. In the middle, an AI-written page made 48 hours before the visit, with coloured lines, a hatched gap, three small flags and red error dots. Red dashed paths run from the errors toward three slices of cheese labelled Tier 0 software, Tier 1 nurse or clinician with a 30-second stopwatch, and Tier 2 steward with a monthly calendar. Most paths stop at a slice. Beside Tier 2, a stack of the month's summaries feeds a few sampled lines into a magnifier, three red tally marks follow, and an arrow leads to a switch labelled AI off. One faint path passes through holes in all three slices and reaches a clipboard labelled chart. A committee labelled Tier 3 quarterly sends a dashed arrow back toward the layers with the note budget rules adjust flags and audits.}
  \label{fig:concept}
\end{figure}

An AI system can turn 14 days of CGM, activity and sleep data into a one-page summary filed in the clinic's electronic medical record (EMR) before each visit (\autoref{fig:concept}). Such summaries are not error-free. An evaluation of clinical notes generated by large language models (LLMs) found a hallucination rate of 1.47\% and an omission rate of 3.45\% at the sentence level~\cite{asgari2025framework}. Asking clinicians to verify every line does not solve the problem, because when physicians must vouch for an entire AI draft, accurate drafts do not shorten their review~\cite{zhang2026hitl}.

This paper makes four contributions. Section~\ref{sec:lit} reviews frameworks for digital transformation and AI adoption and derives four design requirements. Section~\ref{sec:plan} plans the system's pilot, deployment and evaluation in Ontario team-based primary care. Section~\ref{sec:process} presents the main contribution, \emph{Oversight Budgeting}, a process that treats the checking of AI output as clinical work with a fixed time budget. It pairs a Summary Evidence Label with rules that assign each check to software, a nurse, a clinician or an AI steward. Section~\ref{sec:study} designs a randomized experiment and a cluster-randomized trial to test whether the process keeps errors out of the record without adding workload.

\section{Literature Review}\label{sec:lit}

\subsection{Frameworks for digital transformation and implementation}

In Vial's review of 282 publications, organizations respond to disruption by using digital technologies to change how they create value, while structural changes and barriers shape the outcome~\cite{vial2019dt}. In health care, the NASSS framework (nonadoption, abandonment, scale-up, spread and sustainability) traces failure to complexity in the condition, the technology, the value proposition, the adopters, the organization and the wider system, and to their interaction over time~\cite{greenhalgh2017nasss}. The updated Consolidated Framework for Implementation Research (CFIR) gives more weight to innovation recipients and adds equity determinants~\cite{damschroder2022cfir}, and normalization process theory (NPT) focuses on the work people do to make a new practice routine~\cite{may2009npt}.

These frameworks explain why adoption succeeds or fails but give less guidance on running a tool after launch, when the tool itself may change. A multi-year NASSS evaluation of a commercial AI tool found that the framework needed adaptation to capture change over time and in workflow~\cite{severinsen2026nasss}. Nilsen et al.\ argue that generative AI, whose outputs vary and are hard to inspect, is better implemented as an ongoing responsibility than as a one-time rollout~\cite{nilsen2026justanother}. Read through NASSS, a pre-visit summary is complex in most domains, with mixed consumer devices, a generative model, unclear payment for reviewing the data (only 15\% of Canadian physicians in the AMA survey used provincial billing codes for it~\cite{ama2026wearable}) and little spare clinician time. NPT adds that the summary will become routine only if the work it creates, including the work of checking it, is manageable~\cite{may2009npt}.

\subsection{AI process models and governance}

Process models written for AI address part of this gap. Comparing real projects with the Quality Implementation Framework, Nair et al.\ found that AI needs a dedicated implementation phase after planning, a later phase for governance and sustainability, and stakeholder involvement throughout~\cite{nair2025critical}. Governance frameworks describe what responsible use requires. FUTURE-AI sets six principles, including traceability and explainability, and 30 practices across the life of a tool~\cite{lekadir2025future}. The Joint Commission and the Coalition for Health AI list seven elements for health care organizations, among them ongoing quality monitoring and voluntary, blinded reporting of AI safety events~\cite{jcchai2025ruaih}. Ontario's privacy and human rights commissioners ask public institutions to complete privacy, human rights and algorithmic impact assessments and to keep assessing AI after deployment~\cite{ipcohrc2026principles}.

Three limitations stand out. Evidence of benefit is thin. A scoping review covering 2014 to January 2025 found that the reported impact of AI ethics frameworks was limited to process measures such as trust, and no study linked a framework to a health outcome such as patient safety~\cite{chan2025realworld}. Capacity is uneven. Among US hospitals using predictive models, 61\% had checked accuracy on local data and 44\% had checked for bias, and better-resourced hospitals were more likely to have done either~\cite{nong2025current}. Most important, these instruments act on the model or the organization, not on the output a clinician reads. Ontario's AI scribe program illustrates the gap. In procurement testing, all 20 approved vendors produced at least one inaccurate note and nine produced fabricated content, yet clinicians were not required to confirm that they had checked their notes~\cite{auditor2026ai}.

\subsection{The clinician as the last safeguard}

Many policies rely on humans to catch algorithmic errors, yet Green's review of 41 such policies concluded that people often cannot perform the oversight expected~\cite{green2022flaws}. In a randomized trial, 44 physicians trained in AI literacy scored 14.0 percentage points lower on diagnostic reasoning when LLM suggestions had planted errors~\cite{qazi2026automation}, and image-based explanations did not protect clinicians from systematically biased models~\cite{jabbour2023measuring}. In an industry-funded simulation, clinicians reviewing notes unaided found about 12\% of the errors flagged by a validated automated reviewer~\cite{bergman2026notes}, and a 2026 rapid review found that verification of AI output is dropped under heavy workload~\cite{zary2026attention}.

Some designs work better. Explanations reduce overreliance when checking them takes less effort than doing the task alone~\cite{vasconcelos2023explanations}, while cognitive forcing functions reduce overreliance but are the designs users like least~\cite{bucinca2021trust}. A nudge that combined the model's benchmark accuracy with a case-specific traffic-light rating, averaged across three LLMs, raised physicians' diagnostic reasoning scores by 7.6 percentage points~\cite{qazi2026nudge}. Selective review also helps. Directing review to the least-supported cases reached a 5\% residual error rate after 44.6\% of cases had been reviewed, compared with 81.9\% under random review~\cite{oni2026ecs}. Automated checking has limits of its own. LLM-based checkers recognize added or altered content well but perform close to chance on omissions~\cite{fox2026omission}.

Four requirements follow for the summary system. First, checking should be planned and costed like other clinical work, with each check given to the cheapest reliable checker~\cite{zary2026attention,oni2026ecs}. Second, transparency should operate at the level of each statement and show what was measured, what was inferred and where data are missing, which a model-level label such as Model Facts cannot do~\cite{sendak2020modelfacts}. Third, monitoring must fit a small clinic's budget and existing staff~\cite{nong2025current}. Fourth, the system must save more time than it adds. Canada's national AI scribe program, which enrolled 12,019 primary care clinicians, listed time saved and lower cognitive load among its main results~\cite{infoway2026scribe}.

\section{Integration Plan}\label{sec:plan}

\subsection{Setting and workflow}

The plan targets an interprofessional primary care team, such as a Family Health Team, within an Ontario Health Team (OHT). Ontario is creating or expanding more than 300 such teams to connect about two million more people to primary care by 2029~\cite{ontario2025pcap}, and a process proven in one team can spread to many. A registered nurse or diabetes educator reads each summary first, during pre-visit planning, and an AI steward audits summaries each month (Section~\ref{sec:process}). The steward role is a structural change in Vial's sense~\cite{vial2019dt} and fits an existing position. About 60 Quality Improvement Decision Support Specialists, who manage data collection, analysis and reporting, support roughly 70\% of the member teams of the Association of Family Health Teams of Ontario~\cite{afhto2026qids}, and teams without one share a steward across the OHT. Governance sits with the OHT's digital health committee, following the example of an OHT whose primary care digital committee led the selection of an AI scribe~\cite{somers2026oht}.

Forty-eight hours before each diabetes visit, the system gathers the previous 14 days of data from the patient's phone through Apple Health or Android Health Connect. CGM metrics are reported only when at least 70\% of possible readings are present, following the international consensus~\cite{battelino2019tir}, and the clinic sets similar rules for activity and sleep. Deterministic code computes every number and the language model writes only the surrounding text, as in recent agents that analyze wearable data by running code~\cite{merrill2026phia}. The nurse reviews the summary, contacts patients with data gaps and handles issues that do not need a physician. Some health professionals have proposed such a first review by a nurse or care coordinator, according to a systematic review of 33 studies that also recorded concerns about data reliability, extra workload and data overload~\cite{bruckner2025attitudes}. The physician or nurse practitioner then reads one page in the chart, not the patient's phone, as the AMA report recommends~\cite{ama2026wearable}. The system sends no real-time alerts and creates no duty to watch data between visits. Patients without a device can borrow a wristband, and the summary also works without CGM, which the Ontario Drug Benefit funds for recipients on insulin~\cite{ontario2025cgm}.

\subsection{Requirements, rollout and evaluation}

Under Ontario's Personal Health Information Protection Act (PHIPA), the clinic remains the health information custodian and stays accountable for the data~\cite{ipc2026scribes}. The developer acts for the clinic under a written agreement on Canadian data residency, retention and breach handling, patients give express consent at enrolment, and the clinic completes privacy, human rights and algorithmic impact assessments~\cite{ipcohrc2026principles}. Software that analyzes a signal from a signal acquisition system does not meet the first of Health Canada's four criteria for exclusion from device rules~\cite{healthcanada2019samd}, and because the system analyzes CGM signals, a classification opinion will be sought before the live pilot. A Class II or higher classification would require an investigational testing authorization~\cite{canada1998mdr}, with model updates managed under a change control plan modelled on Health Canada's guidance~\cite{healthcanada2025mlmd}.

The rollout follows the phases of Nair et al.~\cite{nair2025critical} in four gated stages. Stage 0 (months 1 to 4) covers co-design with patients and clinicians, workflow mapping, approvals, training and setting the budgets described in Section~\ref{sec:process}. Stage 1 (months 5 to 7) is a silent trial~\cite{kwong2022silent}. Summaries are generated but not shown, and the steward and two clinicians audit them against the raw data using the error categories of Asgari et al.~\cite{asgari2025framework}. Because the conduct of silent trials varies widely and no formal guidance exists~\cite{tikhomirov2026silent}, this protocol and its pass criteria are registered in advance. Stage 2 (months 8 to 14) is a supervised pilot in one clinic with two or three clinicians and 25 to 30 adults with T2D, measuring adoption, fidelity, acceptability and feasibility~\cite{proctor2011outcomes} and reported with DECIDE-AI~\cite{vasey2022decide}.

Stage 3 (months 15 to 50) extends the system to 20 clinics in four or five OHTs. Each clinic enrols about 80 adults with T2D, and clinics start in random order in five waves of four, four months apart. A stepped-wedge design suits an intervention expected to help that cannot start everywhere at once~\cite{hemming2015stepped}. The primary outcome is HbA1c from the Ontario Laboratories Information System, which ICES, a prescribed entity under PHIPA~\cite{ipc2005ices}, already links for people with diabetes~\cite{campitelli2018olis}. The power calculation follows Hussey and Hughes~\cite{hussey2007stepped} and assumes six four-month periods, 30 to 40 HbA1c results per clinic per period, a standard deviation of 1.3 to 1.5 percentage points and an intra-cluster correlation of 0.03 to 0.05, above the medians reported for primary care~\cite{adams2004icc}. Under these assumptions the trial has at least 94\% power, or 88\% with a cluster autocorrelation of 0.8, to detect a 0.3-point difference, slightly below the pooled 0.37-point effect of CGM in non-insulin-treated T2D~\cite{aronson2025cgm}. The analysis uses a linear mixed model with fixed period effects, random clinic effects and an oversight-arm term (Section~\ref{sec:study}). Secondary outcomes include time in range for CGM users, hypoglycemia emergency visits, clinician time and patient experience.

\section{Proposed Novel Process and Instrument}\label{sec:process}

The simplest safeguard would attach a label to every summary and ask a clinician to audit some summaries each month. Both add clinician work of the kind dropped under pressure~\cite{zary2026attention}. Oversight Budgeting instead treats checking time as a budget that is set, spent and reviewed (\autoref{fig:concept}). Before go-live, each clinic agrees on a clinician budget, the median extra time per summary its clinicians accept (30 seconds by default), and a steward budget, the audit hours per month it will fund. Each check goes to the cheapest reliable checker. Software handles what can be checked mechanically, the steward handles checks that need judgment but not speed, and clinicians see only what needs clinical judgment at the visit. A major error is one that could change management if acted on.

\subsection{The Summary Evidence Label}

\begin{figure}[ht]
  \centering
  \includegraphics[width=\linewidth]{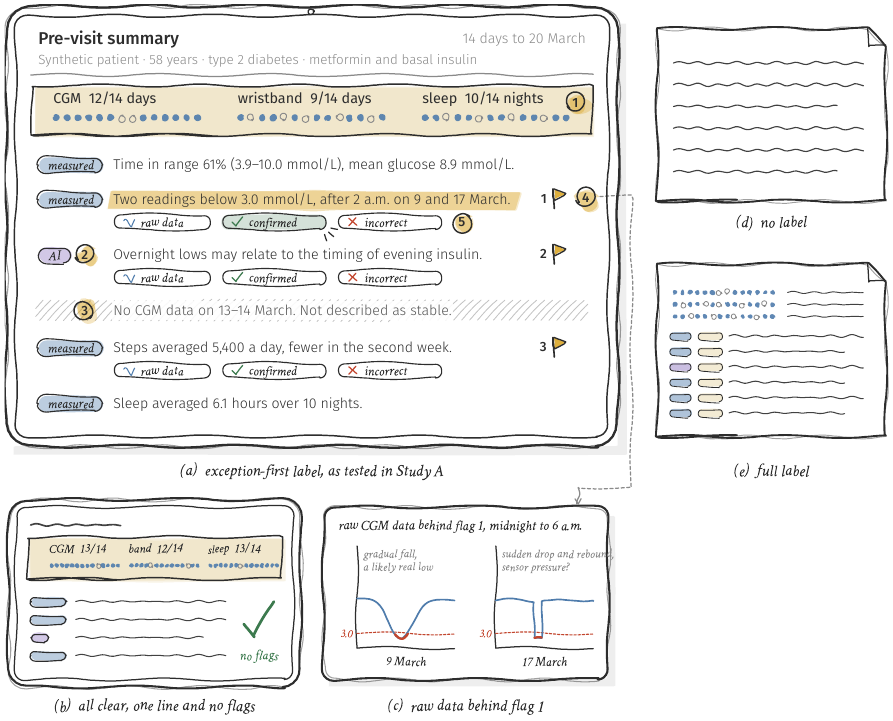}
  \caption{The Summary Evidence Label for a synthetic patient, drawn as a paper prototype. (a)~The exception-first version tested in Study~A. The coverage line shows one dot per day (1), each sentence carries a measured or AI tag (2), a data gap is named and never called stable (3), and at most three flags appear, ranked with hypoglycemia first (4). Flag~3 marks a step count based on only 9 of 14 days of wristband data. Each flag opens the raw data for its window and takes a one-tap answer (5), shown as confirmed for flag~1. (b)~When nothing needs attention, the label shrinks to the coverage line and shows no flags. (c)~The raw data behind flag~1. A gradual fall suggests a real low, while a sudden drop and rebound can come from pressure on the sensor during sleep~\cite{mensh2013susceptibility}. (d,~e)~The no-label and full-label versions that Study~A compares with~(a).}
  \Description{Sketched tablet screen showing a pre-visit summary for a synthetic patient. The coverage line of the main screen shows CGM 12 of 14 days, wristband 9 of 14 days and sleep 10 of 14 nights, with one dot per day. Six statements follow, each tagged measured or AI in hand lettering. The hypoglycemia statement is highlighted and carries flag 1, with its confirmed button tapped. An AI interpretation about evening insulin carries flag 2, and a step count based on thin wristband data carries flag 3. Each flag has buttons for raw data, confirmed and incorrect. A hatched line names a two-day CGM gap. Below, a small screen shows the label for a patient with nearly complete data, CGM 13 of 14 days, wristband 12 of 14 days and sleep 13 of 14 nights, with a green check mark and no flags. Beside it, a card linked to flag 1 shows two overnight glucose traces against a dashed line at 3.0 millimoles per litre, one with a gradual fall and one with a sudden drop and rebound. Two small pages on the right show the same summary with no label and with a dense full label.}
  \label{fig:label}
\end{figure}

The label works statement by statement and stays small when nothing needs attention. When every statement is well supported, it is one line, such as ``CGM 13/14 days $\cdot$ wristband 12/14 days $\cdot$ sleep 13/14 nights''. Each sentence of the summary is tagged as a device measurement or an AI interpretation. Any data gap of two or more days is named and never described as stable. A statement is flagged only if it is an interpretation, rests on insufficient data or describes a safety event, and at most three flags appear, ranked by clinical risk with hypoglycemia first. Each flag opens the raw data for its window in one click and takes a one-tap answer, confirmed or incorrect (\autoref{fig:label}).

\subsection{Tiers of checking}

Tier 0 is software that runs on every summary before filing (\autoref{tab:errors}). It recomputes each number and date from the raw data and deletes any statement that does not match. It also checks a fixed list of events that must be reported whenever present, such as any glucose reading below 3.0~mmol/L, because LLM-based checkers rarely notice omissions~\cite{fox2026omission}. Tier 1 is the nurse or clinician, who reads the one-line label and answers the flags. This targeted answer takes the place of the blanket sign-off that Ontario's Auditor General recommended for AI scribes~\cite{auditor2026ai}. It records that the statements most likely to be wrong were seen, without the full re-verification that keeps review time high~\cite{zhang2026hitl}.

Tier 2 is the AI steward. Each month the steward audits a random sample of 105 statements pooled across its clinics, flagged and unflagged alike~\cite{abourmrad2026evaluation}, and a nurse lead grades the severity of any error found. Statements marked incorrect are reviewed separately. The decision rule uses lot quality assurance sampling~\cite{robertson2006lqas}. Three or more major errors in the random sample switch off AI interpretations, leaving only measurements, until the developer investigates. The rule treats a major-error rate of 1\% per statement as acceptable, above the 0.65\% rate of major hallucinations reported by Asgari et al.~\cite{asgari2025framework}, and 5\% as unacceptable. Under a binomial model, it raises a false alarm in 8.9\% of samples at the acceptable rate and misses 9.9\% at the unacceptable rate. Monthly results go on a control chart~\cite{benneyan2003spc} with a cumulative sum rule to detect drift~\cite{abourmrad2026evaluation}. Tier 3 is the OHT digital health committee. Each quarter it reviews the charts, time spent and error rates by clinic, device and patient group, decides whether to continue, change or stop the system, and reports safety events through a voluntary, blinded channel~\cite{jcchai2025ruaih}.

Monthly reports of clinician time per summary, flags raised and acted on, and steward hours feed three pre-agreed budget rules. Clinician time over budget two months running lowers the flag limit to two. Flag types that rarely prompt action are dropped, except hypoglycemia flags. Steward time over budget leads to automating the most common manual check, or to auditing every two months while results stay within limits.

Oversight Budgeting puts responsible AI principles into practice. The label makes the traceability and explainability principles of FUTURE-AI~\cite{lekadir2025future} visible on every summary, and the steward and committee supply the local monitoring and safety reporting that the Joint Commission guidance calls for~\cite{jcchai2025ruaih}. The design also follows the human factors evidence. Checking becomes cheaper, which is when explanations reduce overreliance~\cite{vasconcelos2023explanations}, and friction is confined to a few statements~\cite{bucinca2021trust}. Flags rest on data coverage, which can be computed exactly, rather than on agreement between models, a weak signal given that 13.4\% of unanimous LLM answers on a medical exam benchmark were wrong~\cite{wang2026unanimously}. In NPT's terms, the process makes the work of checking visible and manageable~\cite{may2009npt}. None of the frameworks in Section~\ref{sec:lit} combines statement-level transparency about missing data, a time budget for human checking with rules for moving checks between people and software, and an audit whose size and decision rule follow from stated error rates. Studies of selective review show that directing attention reduces review effort~\cite{oni2026ecs,zhang2026hitl}, and Oversight Budgeting turns that finding into a routine a clinic can run.

\section{Study to Test the Proposed Process}\label{sec:study}

Study A asks whether the exception-first label helps clinicians catch errors without the time cost of a full label (RQ1). It runs during Stages 0 and 1 and finalizes the label for the pilot. Study B asks whether the full process keeps major errors out of the record in routine care without adding clinician time (RQ2).

\subsection{Study A, a randomized experiment}

Study A compares three versions of the same summaries, one with no label, one with a full label that gives the source and completeness of every statement, and one with the exception-first label of Section~\ref{sec:process} (\autoref{fig:label}). The 210 participants are 70 family physicians, 70 nurse practitioners and 70 registered nurses or diabetes educators, recruited through the participating OHTs and primary care research networks. Each reviews 18 summaries built from realistic synthetic 14-day data in an online EMR-like interface, six per version, with order balanced by a Latin square. In each version, three summaries contain one planted major error and three contain none, following earlier trials that showed clinicians deliberately flawed AI output~\cite{qazi2026automation,jabbour2023measuring}. The errors are of kinds that pass the Tier~0 checks (\autoref{tab:errors}), such as a sensor artifact or an overconfident interpretation, and half rank below the three-flag limit. Participants prepare for the visit as usual and mark anything they believe is wrong.

The primary outcome is detection of the planted error, paired with false alarms. Secondary outcomes are time per summary, quality of the visit plan, appropriate reliance~\cite{schemmer2023appropriate} and NASA-TLX workload~\cite{hart1988nasatlx}. Mixed-effects models test four hypotheses in a fixed order to control the type I error rate. The exception-first label should improve detection over no label without raising false alarms by more than 8 points, take less time than the full label, and match the full label's detection within 10 points. Detection without a label is set at 45\%, near maximum binomial variance, which is conservative for lower baselines like the 12\% reported for unaided review~\cite{bergman2026notes}. Simulation with 4,000 replicates, false-alarm rates of 10 to 20\% and between-participant standard deviations of 0.3 to 0.6 in probit units shows that 210 participants give at least 85\% power to pass all four tests when detection rises from 45\% to 60\% and time differs by 0.25 standard deviations. Study A uses no patient data and requires ethics review.

\subsection{Study B, a cluster-randomized trial in routine care}

Study B is a pragmatic trial nested in Stage 3. As each of the 20 clinics starts receiving summaries, it is randomized to Oversight Budgeting or to standard safeguards, meaning the same summary with an AI disclaimer, usual clinician review, vendor quality checks and incident reporting. Randomization is stratified by wave and OHT and constrained to balance clinic size and the share of patients using CGM~\cite{ivers2012allocation}. Clinics are randomized because the steward, thresholds and governance work at that level. All clinics continue for 12 months after the stepped-wedge period, giving each at least 16 months of follow-up and 400 random summaries for error review.

In both arms, two trained reviewers compare every statement with the raw data, classify errors with the categories of Asgari et al.~\cite{asgari2025framework} and grade their severity, with a third reviewer resolving disagreements. Reviewers see summaries without the label and then check whether each major error appears in the visit note, problem list, orders or patient instructions within seven days. The reference standard is human because an automated checker whose results guide changes becomes part of the intervention~\cite{abourmrad2026evaluation}. The primary outcome is the number of major errors reaching the record per 100 summaries. Clinician time per summary from EMR audit logs, validated by direct observation of 5\% of visits, is then tested against a non-inferiority margin of 30 seconds. Secondary outcomes include errors intercepted, flag precision, steward hours, workload, HbA1c and time in range, all reported by age, sex, place of residence and neighbourhood income following PROGRESS-Plus~\cite{oneill2014progress}.

With the method of Hayes and Bennett~\cite{hayes1999simple}, 10 clinics per arm give at least 81\% power to detect a halving of errors reaching the record for control rates of 3 to 8 per 100 summaries and a between-clinic coefficient of variation up to 0.35. The silent trial bounds this rate and the pilot measures it. For time, with a 60-second standard deviation and an intra-cluster correlation up to 0.14, above the 0.088 median for care processes in Ontario practices~\cite{singh2015icc}, a t-test gives at least 80\% power for non-inferiority. Analyses use mixed models with clinic random effects. The NoMAD survey at 3, 9 and 15 months tracks how the process becomes routine~\cite{finch2018nomad}, about 40 interviews explain the results, and costs are reported per 100 summaries and per major error prevented. The trial follows the Ottawa Statement on cluster randomized trials~\cite{weijer2012ottawa}, with consent from clinicians and patients and an independent committee reviewing error rates in both arms monthly. Both cluster trials will be preregistered and reported with CONSORT 2025~\cite{hopewell2025consort}, CONSORT-AI~\cite{liu2020consortai} and the cluster~\cite{campbell2012cluster} and stepped-wedge~\cite{hemming2018stepped} extensions. The two studies complement each other, as Study A controls which errors appear and Study B measures them in routine care. A positive result would give primary care a tested, costed way to use AI summaries without adding review work.

\bibliographystyle{ACM-Reference-Format}
\bibliography{references}

\appendix
\section{Figures and Table}

\clearpage
{\footnotesize
\begin{xltabular}{\textwidth}{@{}>{\raggedright\arraybackslash}p{2.3cm}>{\raggedright\arraybackslash\hsize=1.3\hsize}X>{\raggedright\arraybackslash}p{1.05cm}>{\raggedright\arraybackslash\hsize=0.85\hsize}X>{\raggedright\arraybackslash\hsize=0.85\hsize}X@{}}
  \caption{Where errors in a pre-visit summary can start, and the check designed to catch each one. Error types follow Asgari et al.~\cite{asgari2025framework} where they apply. Severity follows the definition of a major error in Section~\ref{sec:process}, and equity and privacy mark harms beyond that definition. Examples use the synthetic patient in \autoref{fig:label}. The monthly sample tracks the error rate across all summaries and catches individual errors whenever their statements are drawn. The list can grow as new kinds of error appear, and rows marked ``no designed check'' show where the next version of the process can add a safeguard.}
  \label{tab:errors}\\
  \toprule
  Error and type & Example, summary and data & Severity & Designed first check & If it slips through \\
  \midrule
  \endfirsthead
  \multicolumn{5}{@{}l}{\emph{\tablename~\thetable, continued}} \\
  \toprule
  Error and type & Example, summary and data & Severity & Designed first check & If it slips through \\
  \midrule
  \endhead
  \bottomrule
  \endlastfoot
  \multicolumn{5}{@{}l}{\emph{Starts in the data}} \\
  \addlinespace[2pt]
  Sensor artifact\newline\emph{measurement error} & ``Two readings below 3.0~mmol/L.'' The 17 March reading is a sudden drop and rebound while lying on the sensor~\cite{mensh2013susceptibility}. & Major & Flag~1 ranks the low first, and its raw-data view shows the shape (\autoref{fig:label}c) & Review with the patient at the visit \\
  \addlinespace
  Someone else's data\newline\emph{wrong person} & ``Steps averaged 11,200 a day.'' A family member's phone synced to the same account. & Minor & No designed check & Review with the patient at the visit \\
  \addlinespace
  Thin data\newline\emph{insufficient data} & ``Steps averaged 5,400 a day, fewer in the second week.'' The wristband was worn on 9 of 14 days, below a 70\% rule like the one for CGM~\cite{battelino2019tir}. & Minor & Flag~3, because the statement rests on insufficient data & Monthly sample, as a rate \\
  \midrule
  \multicolumn{5}{@{}l}{\emph{Starts in the computation}} \\
  \addlinespace[2pt]
  Non-wear counted as zero\newline\emph{missing-data handling} & ``Steps averaged 3,500 a day.'' Five days without the wristband were counted as zero steps. & Minor & Stage~1 silent trial, which audits summaries against raw data before go-live & Monthly sample, as a rate \\
  \addlinespace
  Wrong window\newline\emph{aggregation} & ``Mean glucose was 8.4~mmol/L.'' The code averaged 30 days instead of 14. & Minor & Stage~1 silent trial, then the Tier~0 date and window check & Monthly sample, as a rate \\
  \addlinespace
  Clock shift\newline\emph{timestamp error} & ``Lows occur after lunch.'' The device clock was 12 hours off, and the lows were at 2~a.m. & Major & No designed check & Review with the patient at the visit \\
  \midrule
  \multicolumn{5}{@{}l}{\emph{Starts in the language model's text}} \\
  \addlinespace[2pt]
  Wrong value or date\newline\emph{fabrication} & ``Time in range was 72\%'' or ``a low on 12 March.'' The data show 61\% and lows on 9 and 17 March. & Major & Tier~0 recomputes every number and date and deletes the sentence & Monthly sample, as a rate \\
  \addlinespace
  Wrong unit\newline\emph{fabrication} & ``Mean glucose was 160.'' The mean is 8.9~mmol/L, which is 160 only in mg/dL. & Major & Tier~0 recomputes the value and deletes the sentence & Monthly sample, as a rate \\
  \addlinespace
  False ``no''\newline\emph{negation} & ``No lows this fortnight.'' Two readings were below 3.0~mmol/L. & Major & Tier~0 recomputes the count and deletes the sentence & Monthly sample, as a rate \\
  \addlinespace
  Missed low\newline\emph{omission} & The lows are not mentioned. Two readings were below 3.0~mmol/L. & Major & Tier~0 must-report list, then flag~1 & Routine questions about lows at the visit \\
  \addlinespace
  Gap called stable\newline\emph{fabrication} & ``Glucose was stable all fortnight.'' There were no CGM data on 13--14 March. & Major & The label names the gap and blocks ``stable'' & Monthly sample, as a rate \\
  \addlinespace
  Wrong source tag\newline\emph{fabrication} & ``Activity is improving,'' tagged measured. Only step counts exist, and ``improving'' was inferred. & Minor & Tag check, as only sentences with a computed value can be tagged measured & Monthly sample, as a rate \\
  \addlinespace
  Wrong direction\newline\emph{fabrication} & ``Steps rose in the second week.'' They fell. & Minor & Tier~0 recomputes the weekly comparison and deletes the sentence & Monthly sample, as a rate \\
  \addlinespace
  Invented symptom\newline\emph{fabrication} & ``Dizziness at night.'' No symptom data are collected. & Major & Tagged AI and flagged as a possible safety event & Tier~2 audits every statement marked ``incorrect'' \\
  \addlinespace
  Overconfident cause\newline\emph{causality} & ``Evening walks are lowering glucose.'' Walks and lower glucose coincided on four days. & Major & Tier~1 flag, answered ``incorrect'' & Tier~2 audit, and three or more major errors in the random sample switch interpretations off \\
  \addlinespace
  Unrequested advice\newline\emph{out of scope} & ``Reduce evening insulin by 4 units.'' Dosing decisions rest with the clinician. & Major & Tagged AI and flagged, then answered ``incorrect'' & Tier~2 audit and the same switch-off rule \\
  \midrule
  \multicolumn{5}{@{}l}{\emph{Starts with the reader}} \\
  \addlinespace[2pt]
  Confirmed without checking\newline\emph{automation bias} & Flag~2 is wrong but is tapped ``confirmed'' without opening the raw data~\cite{qazi2026automation}. & Major & No designed check & Monthly sample, which includes confirmed statements, as a rate \\
  \addlinespace
  Flags left unanswered\newline\emph{workload} & Flags are skipped on a busy clinic day. & Minor & Monthly report of flags raised and acted on & Tier~3 review, and the budget rules if time runs over \\
  \midrule
  \multicolumn{5}{@{}l}{\emph{Accurate but inappropriate}} \\
  \addlinespace[2pt]
  Stigmatizing wording\newline\emph{bias} & ``Non-adherent to activity advice.'' The data show fewer steps and say nothing about adherence. Such descriptors appear more often in notes about Black patients~\cite{sun2022negative}. & Equity & Tagged AI, which makes it eligible for a flag & Monthly sample, and Tier~3 review of errors by patient group \\
  \addlinespace
  Unneeded sensitive inference\newline\emph{privacy} & ``Often out late on weekends,'' inferred from activity and sleep with no clinical purpose. & Privacy & Tagged AI, which makes it eligible for a flag & Monthly sample, and Tier~3 review \\
\end{xltabular}
}

\end{document}